\documentclass[twocolumn]{openjournal}

\usepackage{xcolor}
\usepackage{textgreek}
\usepackage[utf8]{inputenc}
\usepackage[english]{babel}

\usepackage{hyperref}
\hypersetup{
    unicode, 
    colorlinks=true,
    linkcolor=linkcolor,
    citecolor=linkcolor,
    filecolor=linkcolor,
    urlcolor=linkcolor,
}
\usepackage{color,colortbl}
\definecolor{linkcolor}{rgb}{0.0,0.3,0.5}
\usepackage{tensind}
\tensordelimiter{?}
\DeclareGraphicsExtensions{.bmp,.png,.jpg,.pdf}
\usepackage{verbatim}
\usepackage[normalem]{ulem}
\usepackage{orcidlink}
\usepackage{soul}

\usepackage{amsmath,amsthm,amssymb}
\usepackage{bbold}

\newcommand{\mathbfit}[1]{\textbf{\textit{#1}}}

\newcommand{\erfc}{\operatorname{erfc}}

\graphicspath{ {./figs/} }

\begin{document}
\title{Alternative Force Splittings for Cosmological Tree-Particle-Mesh Simulations}

\author{Timon Thomas \orcidlink{0000-0002-7443-8377}}
\email{tthomas@aip.de}
\affiliation{Leibniz Institute for Astrophysics Potsdam (AIP), An der Sternwarte 16, 14482 Potsdam, Germany}

\begin{abstract}
Cosmological Tree-Particle-Mesh (TreePM) simulations conventionally split the gravitational interaction into short- and long-range contributions using the complementary error function, whose numerical evaluation constitutes a substantial fraction of the cost of the short-range tree walk. I propose compact polynomial splitting functions of $5^\mathrm{th}$ and $8^\mathrm{th}$ order that vanish beyond the splitting scale, and I present the modifications of the TreePM algorithm needed to incorporate them. To establish that they are a viable alternative to the standard approach, I analyse dark-matter-only simulations and compare halo mass functions, power spectra, and force error statistics, finding virtually identical results for all splitting schemes. The newly developed compact polynomial splitting functions reduce the runtime of these simulations by up to $\approx 25\%$. 
\end{abstract}


\maketitle

\section{Introduction}
\label{sec:intro}

The collisionless dynamics of cold dark matter and the long-range nature of gravity impose the need for large-scale simulations to understand how structure formation proceeds in the $\Lambda$CDM paradigm. While cosmological $N$-body simulations are an abundantly used and mature tool to investigate the large-scale dynamics of dark matter nowadays, their development has not yet come to a halt.

Recent progress has been made in the context of hierarchically nested zoom simulations investigating dark-matter haloes with masses comparable to that of the Earth \citep{2020WangVVV}, simulations supporting large-scale observational campaigns \citep{2022Frontiere, 2025EuclidFlagship}, improved timestepping criteria \citep{2011DehnenGravity,2020GrudicTimesteps}, adaptive softening strategies \citep{2023HopkinsSoftening}, and time integrators that directly account for cosmological growth to varying orders and unprecedentedly speed up the simulation of large-scale structure \citep{2013TassevCola,2016FengFastPM, 2025RampfBullfrog}. With the advent of new compute hardware in the form of many-core CPU nodes forming clusters of $\mathcal{O}(10^4 -10^5)$ nodes, accelerator cards, and GPUs, numerical algorithms and simulation code designs are also invariably updated to make use of the newest readily available hardware \citep{2017PotterPKDGRAV,2021GarrisonAbacus,2021SpringelGadget4,2024SchallerSwift,2026DolagOpenGadget}. 

Contemporary simulations of structure formation assume a periodic universe, implying that every mass element interacts gravitationally not only with every other mass element but also with infinitely many periodic images of each interaction partner. Calculating the resulting infinite sum of gravitational forces is made possible by analytical and numerical tricks. This is done, conventionally, by using Ewald summation, which splits the total force or potential into two separate sums \citep{1921Ewald}. The two distinct sums are interpreted as short- and long-range contributions to the total force and potential. The splitting is made possible by multiplying the Newtonian potential by an $\erfc$ factor, which introduces a characteristic splitting scale beyond which the Newtonian potential is rapidly suppressed. This adjusted potential is the short-range potential. The complementary contributions to the Newtonian potential are accounted for in another sum called the long-range potential. Both sums converge quickly, so only a few terms are needed in each. 

This splitting is not only an analytical trick but also enables an efficient numerical evaluation of the potentials in cosmological simulations \citep{1991Hernquist}. Tree-Particle-Mesh (TreePM) methods apply two separate numerical methods to calculate the short-range and long-range potentials \citep{2002Bagla}. A tree method, being either the standard Barnes-Hut algorithm \citep{1986Barnes} or a more sophisticated fast multipole method \citep{1987Greengard}, is used to evaluate the short-range potential. The remaining long-range potential is efficiently calculated on a regular mesh in reciprocal space using the fast Fourier transform, constituting the particle-mesh (PM) aspect of this method. Here, the original Ewald splitting shines with analytical elegance: the short-range kernel in real space and the long-range kernel in reciprocal space can be calculated analytically.

Deviations from this paradigm are rare. In \textsc{Hacc}, the $\erfc$-based approach is used to the extent that the long-range force is calculated using this split. The short-range force is then fitted to the difference between the exact Newtonian force and the force returned by the PM method for particles \citep{2016Habib}. While this method avoids using the $\erfc$ function directly, it does not provide a fundamentally different split. Such an alternative is used in \textsc{GreeM} \citep{2009Ishiyama}. There, a smooth $8^\mathrm{th}$-order piecewise polynomial is used to introduce the force cutoff into the short-range forces.

In this paper, I investigate a similar approach by generalising the functional form of the force splitting and dropping the $\erfc$ splitting in favour of functions that are cheaper to evaluate. My goal is to speed up the short-range force evaluations of the TreePM method, to which evaluating the complementary error function contributes a large chunk of the computational cost. While replacing the complementary error function splitting comes at the expense of analytical elegance, it introduces flexibility and allows me to derive polynomial force splitting functions in a form akin to kernel functions used in smoothed particle hydrodynamics (SPH). Having established the analytical framework for alternative force splittings, I then compare the traditional $\erfc$ splitting to the newly proposed splittings using force error benchmarks and investigate the cost of each splitting using dark-matter-only simulations.

\begin{figure*}
    \centering
    \includegraphics[width=\linewidth]{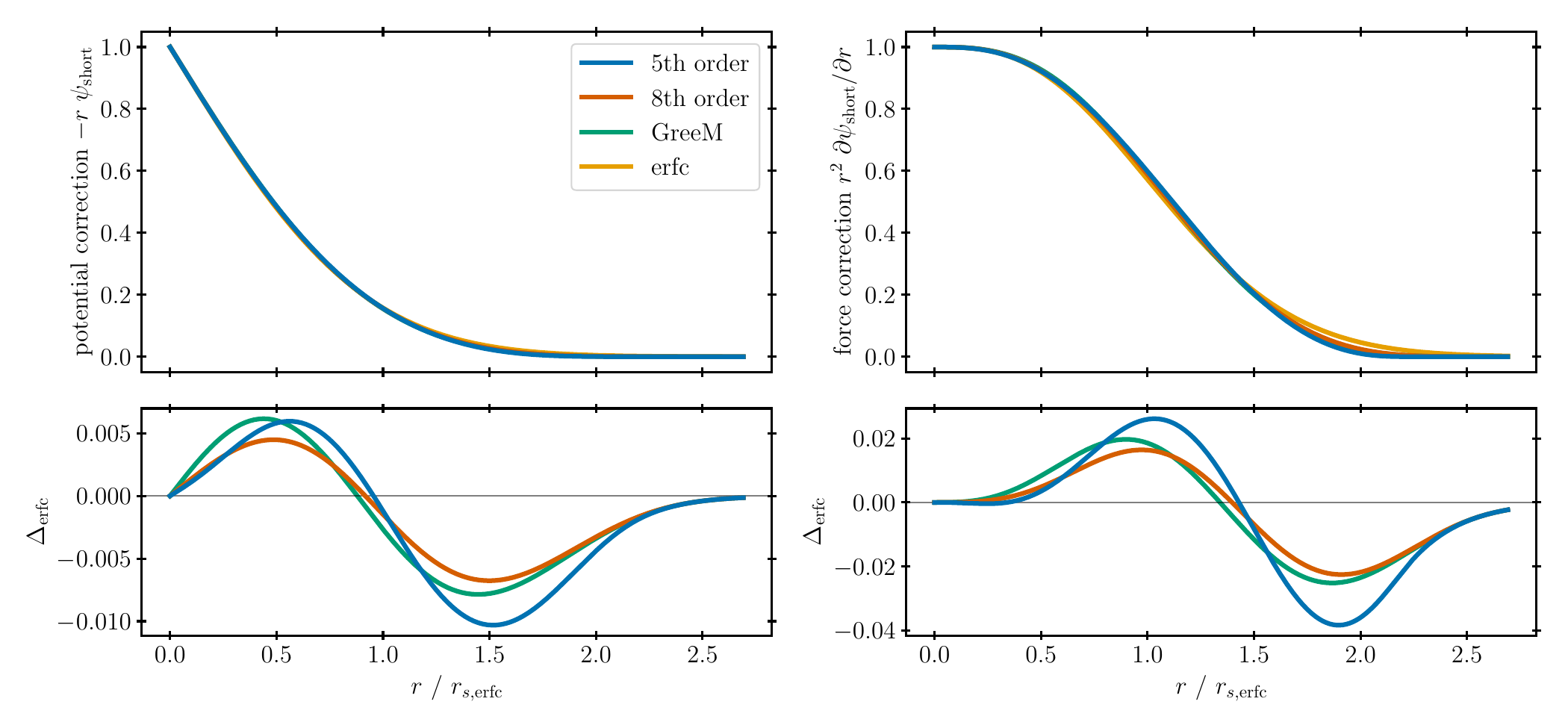}
    \caption{Top panels: Comparison of the splitting functions in terms of the short-range potential correction $-r\,\psi_\mathrm{short}$ (left) and force correction $r^2\,\partial\psi_\mathrm{short}/\partial r$ (right) for the $5^\mathrm{th}$-order, $8^\mathrm{th}$-order, \textsc{GreeM}, and $\erfc$ splittings. The value 1 corresponds to a purely Newtonian short-range potential or acceleration. Bottom panels: Difference of each polynomial splitting and the $\erfc$ splitting. The polynomial splitting scales are matched to $r_{\mathrm{s},\erfc}$ to minimise the difference from the $\erfc$ splitting using Eqs.~\eqref{eq:matching_5th}-\eqref{eq:matching_Greem}.}
    \label{fig:corrections}
\end{figure*}

\section{Conventional Erfc Force Splitting}

In a periodic domain, the Newtonian potential of a single mass $M$ is given by the sum over all its periodic images
\begin{align}
    \phi = - \sum_\mathrm{images}\frac{GM}{r}  \quad\text{where}\quad \psi = -\frac{1}{r} 
\end{align}
is the gravitational kernel of an isolated object at distance $r$ with $G$ being the gravitational constant. To simplify notation in the following discussion, I use the gravitational kernel and assume $GM = 1$. The sum over all periodic images diverges and is calculated by removing the mean density of the universe and, in practice, by splitting the potential into a short-range contribution $\psi_\mathrm{short}$ and a long-range contribution $\psi_\mathrm{long}$:
\begin{align}
\psi = \psi_\mathrm{short} + \psi_\mathrm{long},
\end{align}
where the short-range potential contains the contribution from the nearest few images of the mass, while the long-range potential contains the remaining potential. This scale separation is facilitated by introducing a splitting function $P(\displaystyle {r / r_\mathrm{s}})$, which is $\sim1$ below the splitting scale $r_\mathrm{s}$ and $\sim0$ above it. The short-range and long-range potentials can then be defined by their respective kernels:
\begin{align}
\psi_\mathrm{short}&= -\frac{1}{r} P\left(\displaystyle\frac{r}{r_\mathrm{s}}\right), \label{eq:short_range} \\
\psi_\mathrm{long} &= -\frac{1}{r} \left( 1- P\left(\displaystyle\frac{r}{r_\mathrm{s}}\right) \right).
\end{align}

The conventional splitting function is the complementary error function
\begin{align}
    P(s) = \erfc(s),
\end{align}
with $s=r/r_\mathrm{s}$. This splitting function is employed not only in the original Ewald summation technique \citep{1921Ewald} but also in contemporary TreePM simulation codes.\footnote{The splitting scale I use is twice that used in the \textsc{Gadget} convention.} In such codes, the short-range potential and associated forces are calculated by replacing the ordinary Newtonian kernel with this short-range kernel while calculating the gravitational interactions using the Barnes-Hut tree \citep{1986Barnes} or the fast multipole method \citep{1987Greengard}. The long-range potential and forces are efficiently evaluated by converting the real-space sum over all periodic images to a Fourier-space sum, which requires evaluating the Fourier transform of the long-range kernel. Conveniently, the Fourier transform of radial functions such as the long-range kernel reduces to a one-dimensional integral:
\begin{align}
\mathcal{F} \left\{ \psi_\mathrm{long}\right\}(k) = 4 \pi \int_0^\infty \mathrm{d}r\, \psi_\mathrm{long}(r) r^2 \frac{\sin(rk)}{rk},
\label{eq:fourier_long_range}
\end{align}
which can be readily evaluated for the $\erfc$ splitting function to be:
\begin{align}
    \mathcal{F} \left\{ \psi_\mathrm{long}\right\}(k) = -\frac{4 \pi}{k^2} \exp(-k^2 r_\mathrm{s}^2 /4).
\end{align}
The Gaussian factor rapidly suppresses contributions from small scales below the splitting scale. This implies that the long-range potential accumulates contributions from outside a sphere of the size of the splitting scale while suppressing those from inside. By that means, the pair of short- and long-range potentials separates the gravitational interaction as intended.   

\section{Alternative Force Splitting}

The $\erfc$ split has two shortcomings: firstly, the short-range potential vanishes only asymptotically for large radii. While this is more of a theoretical concern, as the complementary error function suppresses contributions to the potential essentially like a Gaussian, a ramification for its practical use in a numerical code is that sources beyond the splitting scale still contribute to the force and potential, and only sources more distant than a few splitting scales can be safely neglected. A splitting function with compact support would remedy this. Secondly, the $\erfc$ split is based on a transcendental function, which needs to be evaluated numerically to be employed during the tree walk of the short-range potential. This adds a further layer of approximation and also hurts the overall code performance when this numerical approximation contributes a large portion of the total computational cost of a simulation. A splitting function based on elementary functions such as polynomials is free of numerical approximations (up to floating-point errors) and is also readily calculable.  

This transition away from a transcendental function with infinite extent to a compact elementary function is reminiscent of the same discussion in the context of SPH, where the kernel functions, representing how a fluid parcel is distributed in space, no longer consist of Gaussians but rather of compact low-order polynomial functions to speed up the calculation. Of particular interest are the Wendland kernels, which are systematically constructed by multiplying kernels of the form $(1 - r)^n$ by a corrective polynomial which adds a certain property to the kernel function: it ensures that the Fourier transform of the kernel is non-negative \citep{1995Wendland}. As a result, the pressure force is purely repulsive and does not have any attractive modes in it any more. Regions where the Fourier transforms of other SPH kernels are negative cause the pairing instability, which plagues SPH simulations. The Wendland kernels avoid this by construction \citep{2012DehnenSPH}.   

Inspired by this, I first experimented with splitting functions of the form $P(s) = (1-s)^n$, which have a similar shape to that of the complementary error function but smoothly transition from $P(s=0)=1$ to $P(s=1)=0$ and can be set to 0 above $s=1$ to achieve compact support. Moreover, the corrections to the force, the induced tidal tensor, and higher-order expansion terms continuously transition in the same way as long as the order is smaller than $n$. In particular, the smoothness of the force correction is important because discontinuities in this quantity would correspond to sudden changes in the (short-range) gravitational acceleration experienced by a body along its orbit. 

While the previous considerations result in a short-range potential with favourable properties, no direct measures to control the behaviour of the long-range potential towards favourable properties have been taken. To mimic the rapid suppression of small-scale contributions to the long-range potential, I modify the polynomial $(1-s)^4$ such that it loses its slowest decay mode in the integral of Eq.~\eqref{eq:fourier_long_range}.
To keep the original short-range properties, I multiply it by a minimal polynomial whose sole purpose is to optimise the long-range potential in Fourier space. The result of this procedure is a $5^\mathrm{th}$-order polynomial given by:
\begin{align}
P_{5^\mathrm{th}}(s) = \begin{cases}
    (1-s)^4 \left(1 + \frac{3}{2} s\right) & \text{if } s \le 1,  \\
    0 & \text{else,}
\end{cases} 
\label{eq:splitting_5th}
\end{align}
whose Fourier-transformed long-range potential is lengthy and given in App.~\ref{app:fourier} but decays as
\begin{align}
    \mathcal{F} \left\{ \psi_\mathrm{long, 5^\mathrm{th}}\right\}(k) = \mathcal{O}(k^{-6}),
\end{align}
instead of $\mathcal{O}(k^{-4})$. Going to the next even order in decay is first possible for $n=6$, for which I get:
\begin{align}
P_{8^\mathrm{th}}(s) = \begin{cases}
    (1-s)^6\left(1 + 3 s + 3s^2\right) & \text{if } s \le 1,  \\
    0 & \text{else,}
\end{cases}
\label{eq:splitting_8th}
\end{align}
whose Fourier-transformed long-range potential behaves like
\begin{align}
    \mathcal{F} \left\{ \psi_\mathrm{long, 8^\mathrm{th}}\right\}(k) = \mathcal{O}(k^{-8}),
\end{align}
whereas the decay would be as $\mathcal{O}(k^{-4})$ without the long-range potential correction term.

\begin{figure}
    \centering
    \includegraphics[width=\linewidth]{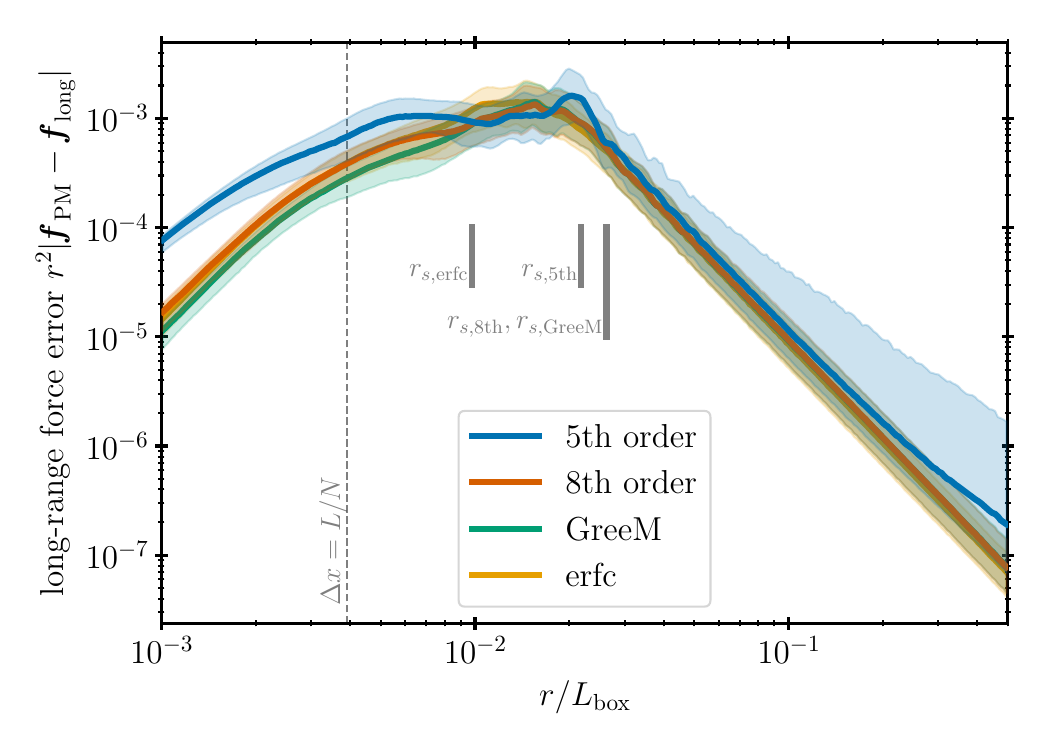}
    \caption{Long-range force error of the PM method as a function of distance for the different splits. Solid lines show the median and shaded bands the 20$^\mathrm{th}$ to 80$^\mathrm{th}$ percentiles; the dashed vertical line indicates the cell size, while the short vertical lines indicate the splitting scales used.}
    \label{fig:long-range-error}
\end{figure}

Besides the compact support ending at $s=1$, these polynomials share favourable properties with the complementary error function: all are monotonically decreasing functions, implying that there is a smooth transition between short- and long-range forces, and they do not exceed 1, meaning that the total force is a convex combination of short- and long-range forces. If the splitting function exceeded 1, the short-range force would overshoot the Newtonian force and would need to be compensated for by the long-range force. 

\subsection{Matching splitting scales}

In their current form, the new polynomial splitting functions are hardly comparable to one another or to the complementary error function splitting. For a given choice of the splitting scale, the $8^\mathrm{th}$-order polynomial falls off more rapidly than its $5^\mathrm{th}$-order counterpart, meaning that the two kernel-like functions have different effective widths and intrinsic characteristic scales where the force splitting takes place. To establish a baseline, I adjust the splitting scale for each polynomial $P(s)$ by least-squares fitting it against the complementary error function. This adjusts the effective widths of the polynomial splitting functions such that they are comparable to the standard $\erfc$-based splitting. I also include the \textsc{GreeM} polynomial splitting function in this and the forthcoming analysis. The results of this fitting procedure, expressed as conversion factors between the polynomial and the $\erfc$ splitting scales, are
\begin{align}
    r_{\mathrm{s}, 5^\mathrm{th}} &= 2.23~ r_{\mathrm{s}, \erfc} \label{eq:matching_5th},\\
    r_{\mathrm{s}, 8^\mathrm{th}} &= 2.69~ r_{\mathrm{s}, \erfc} \label{eq:matching_8th},\\
    r_{\mathrm{s}, \mathrm{GreeM}} &= 2.68~ r_{\mathrm{s}, \erfc}  \label{eq:matching_Greem}.
\end{align}
Choosing the splitting scale for all polynomial splittings in this way will match them to their $\erfc$ counterpart for any given choice of $r_{\mathrm{s}, \erfc}$. Besides matching the overall functional shape of the splitting functions, adjusting the splitting scale in this way will allow me to fairly compare the error and performance characteristics of all approaches. 

This fitting procedure can be justified a posteriori by acknowledging how similar the polynomial splitting functions look next to the $\erfc$ baseline in Fig.~\ref{fig:corrections}. The remainder of this paper is dedicated to characterising the numerical errors resulting from applying these new polynomial splittings in the context of the TreePM algorithm.

\section{Long-range force error}

The error of the short-range forces can be tuned to be arbitrarily small by adjusting the node-opening criteria for any choice of the splitting scale. This is not the case for the PM method and the long-range forces. Their maximum errors depend on the employed mass deposition and force interpolation schemes, while being almost independent of the resolution of the PM grid if the splitting scale is fixed to be a few cell sizes, as is common practice. To compare this long-range force error between my proposed polynomial and the established $\erfc$-based splittings, I calculate the long-range force on an $N^3=256^3$ PM grid between two particles using the triangular-shaped cloud (TSC) kernel, while accounting for its deconvolution in Fourier space, and compare it to the expected analytical long-range force, which is given by the difference between the Ewald-summed force and the short-range force as given by one of the force splits. The simulation domain has a side length of $L_\mathrm{box}=1$, and the splitting scale is set to $r_{\mathrm{s}, \erfc} = 2.5 L_\mathrm{box} / N$ for the $\erfc$ splitting, while the splitting scales for the polynomial functions are scaled accordingly. The PM force is calculated using spectral differencing and depends on the position of the mass-depositing particle with respect to the grid due to the discrete nature of the mass deposition. This test is repeated for 10 random positions of the mass-depositing particle. For a given mass-depositing particle, I calculate the force and evaluate the force error at $10^6$ randomly distributed positions within the simulation box. 

The results of all these runs are then analysed together, and the resulting statistics are shown in Fig.~\ref{fig:long-range-error}, where I plot the median as well as the 20$^\mathrm{th}$ to 80$^\mathrm{th}$ percentiles of the force error as functions of distance between the mass-depositing particle and the position at which the force is evaluated. All force errors peak around scales roughly coinciding with their respective splitting scales and have similar maximum values of around $10^{-3}$. They all show asymptotically decaying errors at small and at large distances. Apart from the $5^\mathrm{th}$-order polynomial split, the error statistics trace each other very closely, especially at large distances, where hardly any differences are visible. The split that is based on the $5^\mathrm{th}$-order polynomial is an outlier at small distances, where, at scales below the grid resolution, its error is up to a factor of $\approx 5$ larger than that of all the other tested splitting functions. This can be traced back to the shallower decline of its Fourier-transformed long-range potential, for which the $5^\mathrm{th}$-order polynomial has a low-order asymptotic suppression of high-wavenumber / small-scale contributions.

This apparently poor performance of the $5^\mathrm{th}$-order polynomial splitting prompted me to develop the $8^\mathrm{th}$-order polynomial. I will show in the next section that this larger long-range force error does not result in a tangible underperformance of the numerical error statistics for a real application simulation.

\begin{figure*}
    \centering
    \includegraphics[width=\linewidth]{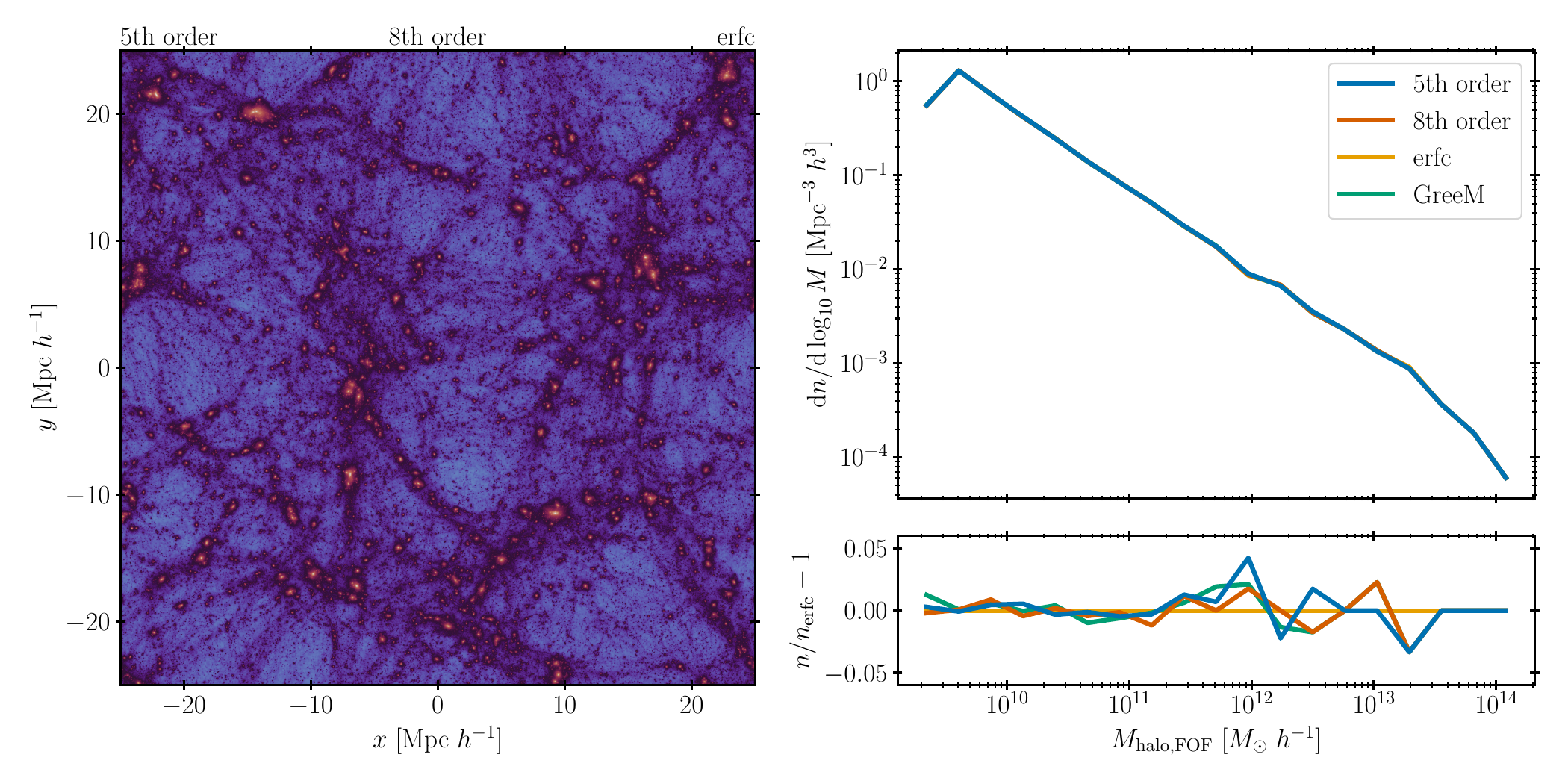}
    \caption{Left: Projection of the dark-matter density at $z=0$ through the whole simulation box. The image is divided into three vertical stripes showing the $5^\text{th}$-order, $8^\text{th}$-order and $\erfc$ simulations. There are no visible seams, indicating that all three simulations yield similar results. Right: Halo mass functions and their relative differences with respect to the $\erfc$-based result for all four simulated splittings. }
\label{fig:overview}
\end{figure*}

\begin{figure}
    \centering
    \includegraphics[width=\linewidth]{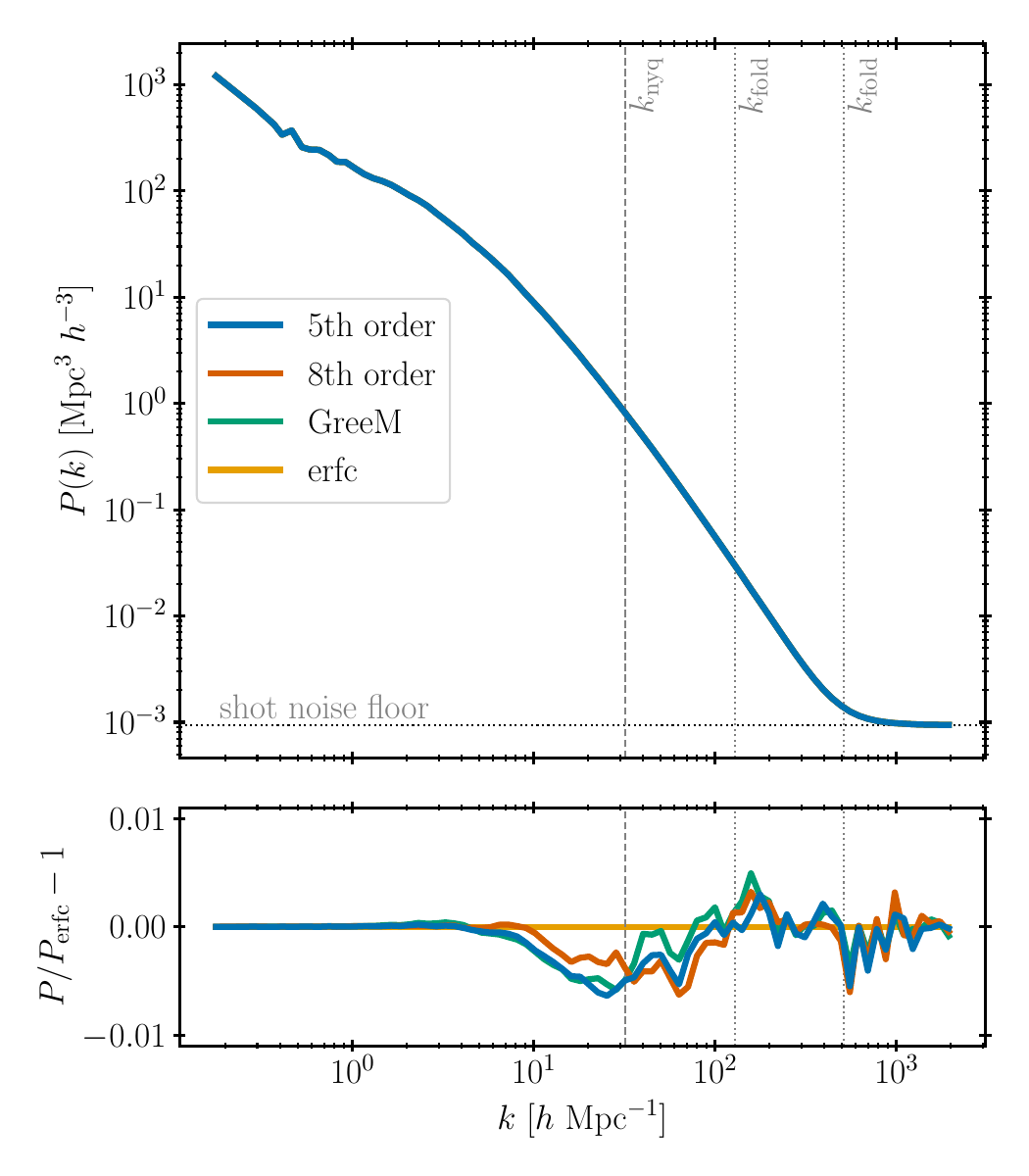}
    \caption{Top: Power spectra of the overdensity field calculated for all splitting functions on an effective $32768^3$ grid for the $512^3$-particle simulations. The vertical lines mark the Nyquist wavenumber of the initial conditions, $k_\mathrm{nyq}$, and wavenumbers at which the power spectra were folded, $k_\mathrm{fold}$, to increase the dynamic range of this plot. All four lines overlap almost exactly. Bottom: Relative difference between the power spectra and the power spectrum calculated with the $\erfc$ split. }
    \label{fig:short_range_powerspectrum}
\end{figure}

\begin{figure*}
    \centering
    \includegraphics[width=\linewidth]{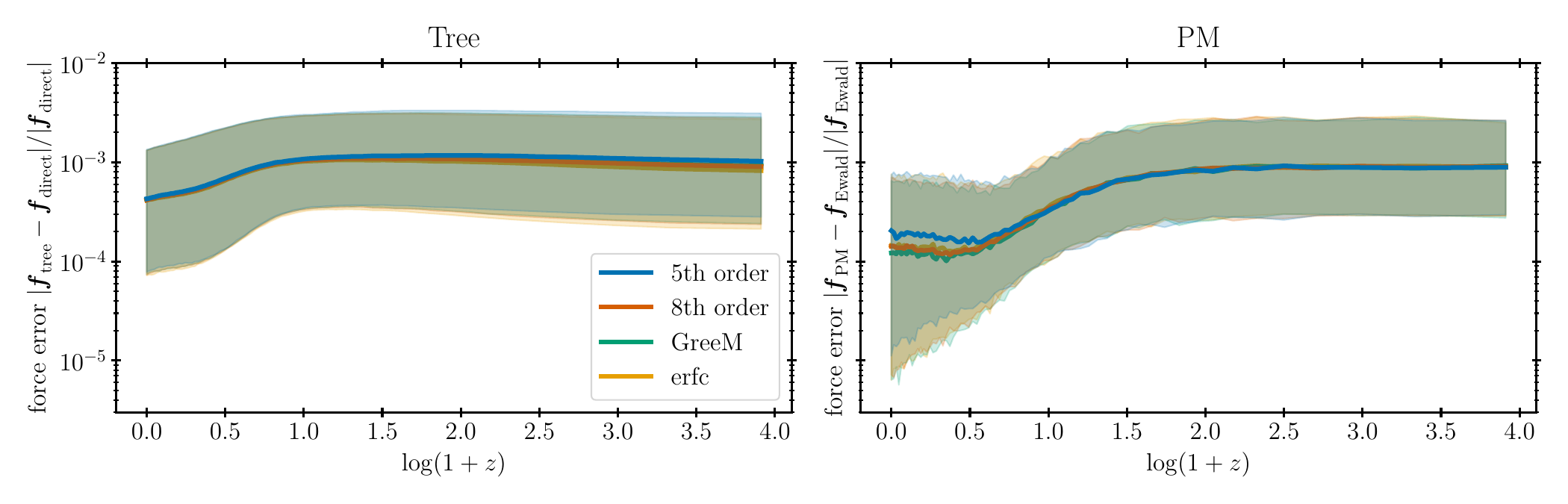}
    \caption{Left: Evolution of the relative force error of the short-range force as calculated by the tree algorithm compared to the exact result from direct summation.  Right: Evolution of the relative force error of the long-range force as calculated by the PM algorithm compared to the exact result from direct Ewald summation. Both panels: The solid lines are the median force errors, while the shaded regions are the 5$^\mathrm{th}$ to 95$^\mathrm{th}$ percentiles. The force errors are evaluated for the $256^3$ simulation set. }
    \label{fig:redshift-error}
\end{figure*}

\section{Numerical Comparisons}

The simulations follow $N^3 = 256^3$ and $512^3$ equal-mass particles in a cubic box with side length $L_\mathrm{box} = 50\,\mathrm{Mpc}\, h^{-1}$ and assume the Planck PR4 $\Lambda$CDM cosmology \citep{2024Tristram}. Their initial conditions are generated at redshift $z=49$ with the third-order Lagrangian perturbation theory (3LPT) approximation \citep{2021Michaux}, using a power spectrum computed with the CAMB code \citep{2000Lewis}.

I evolve these initial conditions in simulations that differ only in the employed force splitting: the $\erfc$ splitting, the $5^\mathrm{th}$- and $8^\mathrm{th}$-order, as well as the \textsc{GreeM} polynomial splittings. All other numerical parameters are identical across runs for a given resolution. Timesteps are assigned using the standard acceleration-based criterion $\Delta t = \sqrt{\eta h / g}$ with $\eta = 0.025$, where $h$ is the softening length and $g$ is the gravitational acceleration. Particles are integrated with the hierarchical timestepping scheme \citep{2012Pelupessy, 2021SpringelGadget4}. The PM grid resolution is the same as the one used for the initial conditions, and I use the TSC kernel to interpolate between particle and mesh. The splitting scale is set to $r_{\mathrm{s},\erfc}=2.5\, L_\mathrm{box}/N$, while the polynomial splitting scales are scaled accordingly. The short-range tree walk is extended out to $5r_{\mathrm{s},\erfc}$. The short-range gravity is calculated with the Barnes-Hut algorithm including mass, centre-of-mass, and quadrupole moment information for all tree nodes (see App.~\ref{app:tree}), which are opened according to a relative multipole acceptance criterion targeting a force error of $\epsilon \sim 0.001$, complemented by a geometric opening criterion of $\theta > 0.9$. Particle-particle interactions are softened using the Ferrers $n=2$ kernel \citep{1877Ferrers, 2001Dehnen}. The softening length is $h=3.91~\mathrm{kpc}\,h^{-1}$ for the $256^3$ and $h= 1.95~\mathrm{kpc}\,h^{-1}$ for the $512^3$ simulation runs. The $\erfc$ function is calculated using a numerical approximation based on a Padé expansion. Details are given in App.~\ref{app:erfc}.

Figure \ref{fig:overview} gives a visual impression of the results for the $512^3$ simulations. Its left panel shows the projected dark-matter density at $z=0$ for the $5^\mathrm{th}$-order, $8^\mathrm{th}$-order, and $\erfc$ simulations, each occupying a vertical stripe covering one third of the image. If the simulations differed fundamentally, vertical seams would be visible at the boundaries between the stripes. No such seams are visible, indicating that the simulations are fairly comparable. The right panel shows the halo mass functions at $z=0$ of all four simulations, where the haloes are identified with the friends-of-friends (FOF) halo finder using the standard linking length of $b=0.2$ for the simulation runs with $512^3$ particles. Differences between the individual simulations are in the few per cent regime, indicating that mass assembly and structure formation proceed in nearly identical ways for all splittings. The largest deviations are visible at the high-mass end, where the mass function is notoriously noisy because it is inferred from a small number of objects.

\subsection{Power spectra}

To investigate the differences further, I calculate the power spectra of the overdensity field at $z=0$ for the $512^3$ simulation set, by depositing the particle masses onto a $1024^3$ grid with the cloud-in-cell scheme. To enhance the dynamic range probed by the power spectra, I repeat this calculation three times, each time restricting the modes probed by the power spectra using the method described in Sec.~6 of \citet{1998Jenkins}. At each iteration, the resolution is increased by a factor of 4, and only wavenumbers up to half the Nyquist wavenumber of each iteration are used. Using this method, the power spectra are calculated on an effective 32768$^3$ grid. In this way, scales down to the shot noise and beyond the Nyquist wavenumber of the initial conditions are accessible. Power on these scales is absent from the initial conditions and is generated entirely by non-linear dynamics and therefore traces structure formation. This high-wavenumber / small-scale regime is also below the employed splitting scale and mostly governed by the short-range gravitational forces. Therefore, if the particular choice of a splitting function introduced systematic biases into the tree algorithm, they would show up on these scales. The resulting power spectra, shown in the top panel of Fig.~\ref{fig:short_range_powerspectrum}, exhibit no visible differences. The bottom panel shows that the relative differences with respect to the power spectrum of the $\erfc$ simulation remain in the sub-per cent regime. Some differences are expected: orbits inside virialised haloes are chaotic, which introduces a degree of randomness such that small differences on small scales arise even from tiny numerical perturbations. The differences observed here are consistent with, and tend to be smaller than, those observed in code-comparison projects or in comparison runs of a single code with different numerical parameters \citep{2016Schneider, 2019Garrison}.

\subsection{Force errors}

The previous results already establish that the simulations progressed in a nearly identical manner until $z=0$, which suggests that the choice of splitting function introduces no significant additional error. To quantify the numerical errors associated with the gravitational forces for the $256^3$ simulation set, I plot in Fig.~\ref{fig:redshift-error} the relative force errors of the short-range forces as evaluated by the tree algorithm and the errors induced by the PM solver in the long-range forces. For both, I plot the median force error as a line and the $5^\mathrm{th}$ to $95^\mathrm{th}$ percentiles of the force error statistics as shaded regions. 

To evaluate the short-range force errors, I compare the forces calculated by the tree algorithm for 10\,000 randomly chosen particles, named $\mathbfit{f}_\mathrm{tree}$, to the ones resulting from a direct $N^2$ summation over all particles in the simulation, named $\mathbfit{f}_\mathrm{direct}$. All simulations have essentially the same numerical error and the same well-behaved error statistics around the required force error of $10^{-3}$, which is targeted by the node-opening criterion in the simulation setup. Slightly lower numerical errors can be seen for the $\erfc$ splitting at high redshift. This difference starts to disappear at lower redshift. At low redshift, the short-range force is the major contributor to the total gravitational force because structure formation concentrates mass into regions well below the splitting scale, where the long-range forces are, by construction, small. 

To compare the long-range forces, I calculate the analytically expected forces for 1\,000 randomly chosen particles, named $\mathbfit{f}_\mathrm{Ewald}$, through the Ewald summation technique but remove the expected contribution coming from the short-range force. The result is then compared to the force calculated by the PM solver, named $\mathbfit{f}_\mathrm{PM}$, to evaluate the long-range force error. This numerical error is likewise small and well behaved. Essentially no difference between the individual splitting approaches can be seen at high redshift, where the particle distribution in the simulation is still homogeneous. Once structure formation reshapes the dynamical landscape of the simulation, the $5^\mathrm{th}$-order polynomial splitting simulation shows slightly elevated median error levels around $2\times10^{-4}$ compared to the higher-order splittings, whose error levels are a factor of $\approx 1.5$ below that. While this difference exists, the median error resulting from the $5^\mathrm{th}$-order polynomial splitting is still sufficiently low. 

\subsection{Performance comparison}

\begin{figure}
    \centering
    \includegraphics[width=\linewidth]{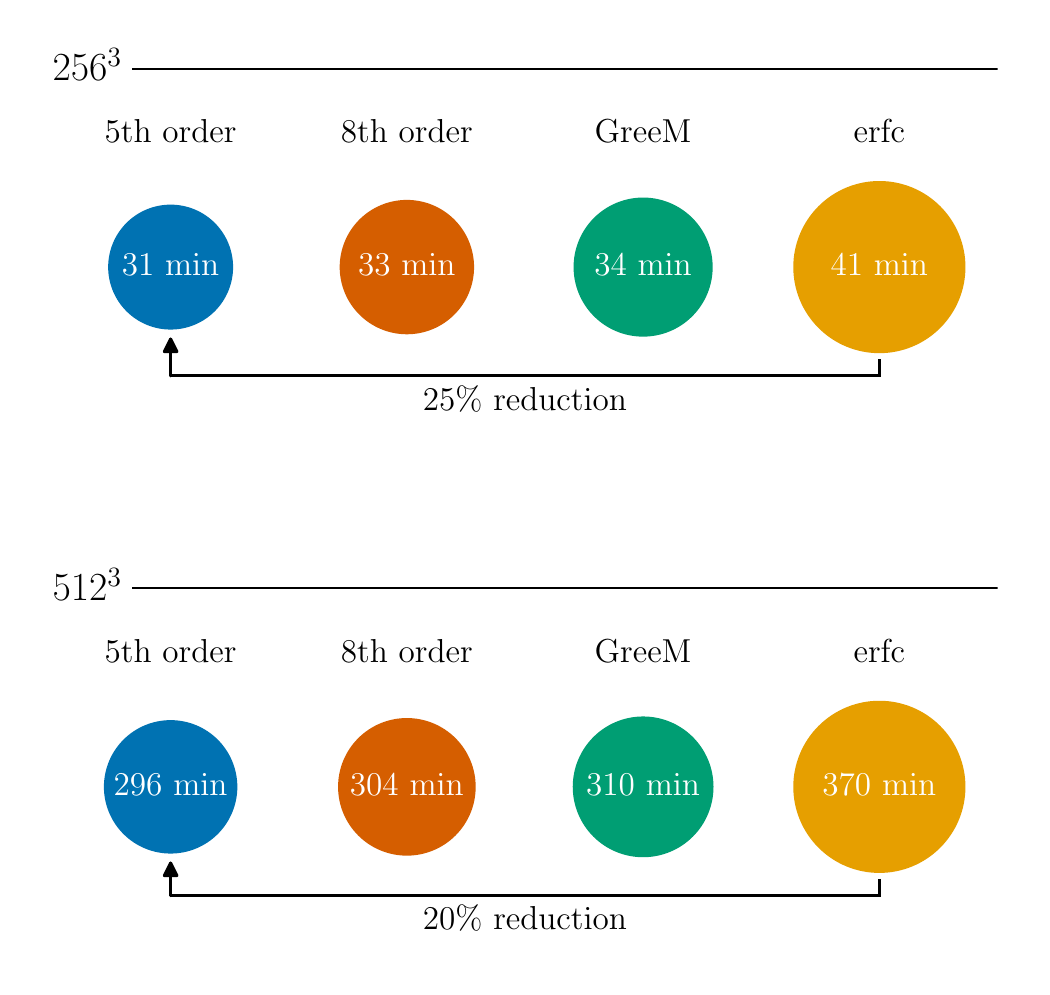}
    \caption{Runtime comparison of the four tested splittings, measured as the wall-clock time needed for the whole simulation.}
    \label{fig:cost_comparison}
\end{figure}

Having established that the choice of the potential and force splitting function has negligible consequences for the simulation in terms of the resulting structure and numerical errors, I turn to the remaining question of whether switching from the de facto standard $\erfc$ splitting to alternatives would have computational advantages. To answer this, I compare the total runtimes of all simulations in Fig.~\ref{fig:cost_comparison}. The simulations were performed on a single node hosting four NVIDIA H100 NVL graphics cards.

The quoted numbers include contributions from domain decomposition, IO, tree construction, and communication. Even so, dropping the transcendental $\erfc$ function from the force calculation reduces the runtime by up to $\sim25\%$ for the $256^3$ run and $\sim20\%$ for the $512^3$ run when using the $5^\mathrm{th}$-order polynomial splitting. The $8^\mathrm{th}$-order polynomial splitting simulation completed in a similar runtime to that of the \textsc{GreeM} polynomial splitting simulation. 

\section{Summary \& Conclusions}

In this paper, I generalised the force splitting used in TreePM methods and replaced the conventional $\erfc$ splitting by compact polynomial splitting functions. Inspired by kernel functions used in SPH, I constructed $5^\mathrm{th}$- and $8^\mathrm{th}$-order polynomials that vanish beyond the splitting scale, smoothly connect short- and long-range forces, and are designed such that their long-range kernels in Fourier space rapidly decay.

Idealised tests of the PM force show that all splittings reach comparable maximum long-range force errors of around $10^{-3}$. The $5^\mathrm{th}$-order polynomial shows elevated errors below the mesh scale. This shortcoming is alleviated by going to higher order, as done for the $8^\mathrm{th}$-order polynomial. In dark-matter-only simulations evolved to $z=0$, all splittings yield almost identical density fields and halo mass functions, power spectra that agree at the sub-per cent level, and similarly low short- and long-range force error statistics throughout the evolution. At the same time, avoiding the evaluation of the $\erfc$ function and a function with compact support reduce the total simulation runtime by up to $\sim25\%$.

Polynomial force splittings therefore offer a simple, accurate, and economical alternative to the $\erfc$ splitting that can be readily adopted in existing TreePM codes.

\section*{Acknowledgements}

I acknowledge support from the European Research Council under ERC-AdG grant PICOGAL-101019746. I gratefully acknowledge the computing time granted by the Resource Allocation Board and provided on the supercomputer Emmy/Grete at NHR-Nord@Göttingen as part of the NHR infrastructure. The calculations for this research were conducted with computing resources under the project bbp00070. I used GenAI tools by OpenAI and Anthropic while preparing this work. I take full responsibility for the text and content of this article.

\bibliographystyle{apsrev4-1}

\bibliography{main}

\begin{appendix}

\section{Long-range potential in Fourier space}
\label{app:fourier}

The long-range potentials of the individual splitting schemes can be calculated using Eq.~\eqref{eq:fourier_long_range}. This can be done analytically for the presented polynomial splitting functions. Plugging the definition of the $5^\mathrm{th}$-order splitting function in Eq.~\eqref{eq:splitting_5th} into the integral and solving it results in
\begin{align}
    \mathcal{F} \left\{ \psi_\mathrm{long, 5^\mathrm{th}}\right\}(k) = -\frac{4\pi}{k^2} \left[\frac{60\cos(k r_\mathrm{s})}{(k r_\mathrm{s})^4} + \frac{120}{(k r_\mathrm{s})^4} - \frac{180\sin(k r_\mathrm{s})}{(k r_\mathrm{s})^5}\right],
\end{align}
while the result for the $8^\mathrm{th}$-order polynomial splitting function defined in Eq.~\eqref{eq:splitting_8th} reads:
\begin{align}
    \mathcal{F} \left\{ \psi_\mathrm{long, 8^\mathrm{th}}\right\}(k) = -\frac{4\pi}{k^2} \left[ -\frac{5040 \cos(k r_\mathrm{s})}{(k r_\mathrm{s})^6} + \frac{120960 \cos(k r_\mathrm{s})}{(k r_\mathrm{s})^8} + \frac{20160}{(k r_\mathrm{s})^6} + \frac{45360\sin(k r_\mathrm{s})}{(k r_\mathrm{s})^7} - \frac{120960}{(k r_\mathrm{s})^8} \right].
\end{align}

These functions can be evaluated at the wavenumbers needed and readily tabulated for the PM solver to save computational time at runtime. I note that one has to be careful while implementing these expressions: at low $k$, the individually large terms in the brackets cancel each other out, which may not be accurately achieved using floating-point arithmetic. In this limit, a low-order Taylor expansion of the functions can be used, or the integral in Eq.~\eqref{eq:fourier_long_range} can be evaluated numerically.

\section{Short-range acceleration}
\label{app:tree}

In this appendix, I describe how the gravitational acceleration coming from the short-range potential employing the various splitting functions can be calculated using an ordinary Barnes-Hut tree algorithm. To do this, I borrow the definition of the gravity tensor factors from \citet{2021SpringelGadget4}:
\begin{align}
    g_n(r) = -\left( \frac{1}{r} \frac{\mathrm{d}}{\mathrm{d}r}\right)^n \psi(r),
\end{align}
which, for my case in Eq.~\eqref{eq:short_range}, can be evaluated to be:
\begin{align}
g_0(r) &= \frac{P(s)}{r}, \\
g_1(r) &= -\frac{1}{r^3} \left[P(s) - sP'(s)\right], \\
g_2(r) &= \phantom{-}\frac{3}{r^5} \left[P(s) - sP'(s) + \frac{1}{3}s^2P''(s)\right], \\
g_3(r) &= -\frac{15}{r^7} \left[P(s) - sP'(s) + \frac{6}{15} s^2P''(s) - \frac{1}{15} s^3 P'''(s)\right],
\end{align}
where $s = r / r_\mathrm{s}$ as before. Each of those expressions can be separated into a factor that coincides with the result for a simple Newtonian potential and a factor that corresponds to a correction coming from the splitting function. Writing
\begin{align}
g_n(r) = N_{n}(r) \, P_n(s), 
\end{align}
one can prove by induction that 
\begin{align}
N_{n}(r) = (-1)^n \frac{(2n - 1)!!}{r^{2n+1}} \quad \mathrm{with} \quad N_0 = \frac{1}{r}, N_1 = -\frac{1}{r^3}, N_2 = \frac{3}{r^5}, \mathrm{and}\,\, N_3 = -\frac{15}{r^7}
\end{align}
are the Newtonian gravity tensor factors and that the corrective factors obey the recursion relation:
\begin{align}
P_n(s) = P_{n-1}(s) - \frac{s}{2n - 1} P'_{n-1}(s),
\end{align}
which, for my $5^\mathrm{th}$- and $8^\mathrm{th}$-order polynomial splitting functions, evaluate to
\begin{alignat}{2}
P_0(s) &\stackrel{5^\mathrm{th}}{=} (1-s)^4 \left(1 + \frac{3}{2} s\right) &&\stackrel{8^\mathrm{th}}{=} (1-s)^6\left(1 + 3 s + 3s^2\right), \\
P_1(s) &\stackrel{5^\mathrm{th}}{=} (1 - s)^3 (1 + 3s + 6s^2) &&\stackrel{8^\mathrm{th}}{=} (1 - s)^5 (1 + 5s + 15s^2 + 21 s^3), \\
P_2(s) &\stackrel{5^\mathrm{th}}{=} (1 - s)^2 (1 + 2s + 3s^2 + 4s^3) &&\stackrel{8^\mathrm{th}}{=} (1 - s)^4(1 + 4s + 10 s^2 + 20s^3 + 35s^4), \\
P_3(s) &\stackrel{5^\mathrm{th}}{=} 1 - s^4 &&\stackrel{8^\mathrm{th}}{=} (1-s)^3 (1 + 3s + 6s^2 + 10s^3 + 15s^4 + 21s^5),
\end{alignat}
on $s\in[0,1]$ and zero otherwise.

The short-range acceleration exerted by a node in the tree algorithm is then calculated based on its mass $M$ and second-order mass moment
\begin{align}
    H_{ij} = \sum_{\mathrm{children}} \left(H_{\mathrm{child}
    , ij} + M_\mathrm{child} \,d_{i} d_{j} \right),
\end{align}
where the sum ranges over all child nodes or particles encompassed by this node with masses $M_\mathrm{child}$ at centre-of-mass offsets of $\mathbfit{d} = \mathbfit{x}_\text{child} - \mathbfit{x}_\text{com}$, where $\mathbfit{x}_\text{child}$ is the position of the child particle or the centre of mass of a child node and $\mathbfit{x}_\text{com}$ is the centre-of-mass coordinate of the node under consideration. This results in an expression for the individual Cartesian components of the acceleration:
\begin{align}
a_i = M g_1(r) r_i + \frac{1}{2} \sum_{jk} H_{jk} D_{ijk},
\end{align}
where $\mathbfit{r}= \mathbfit{x} - \mathbfit{x}_\text{com}$ is the separation vector between an evaluation position $\mathbfit{x}$ and the node; the rank-3 tensor connecting acceleration and second-order mass moment is given by
\begin{align}
D_{ijk} = g_2(r) (\delta_{ij} r_k + \delta_{jk} r_i + \delta_{ik} r_j) + g_3(r) r_i r_j r_k.
\end{align}
The same expression for the acceleration can be used for particle-particle interactions by setting $H_{jk} = 0$.

\section{Complementary Error Function Approximation}
\label{app:erfc}
The complementary error function is defined by
\begin{align}
    \erfc(x) = \frac{2}{\sqrt{\pi}} \int_x^\infty\mathrm{d}t \exp\left(-t^2\right),
\end{align}
for which I seek an approximation that can be evaluated cost-efficiently. The approximation should be close enough to the true complementary error function that errors resulting from the $\erfc$ approximation are generally smaller than the errors accumulated in the tree walk for the short-range forces. Furthermore, the approximation should consist of simple functions that can be evaluated efficiently on modern compute hardware. I impose the additional requirement that my approximation must capture the exponential suppression of $\erfc$ for large $x$ because this is what screens short-range forces so that only the closest image needs to be accounted for. After testing several variants and orders of approximation, I settled on using a $[4/4]$ Padé approximation of $\exp\left(x^2\right)\erfc(x)$ to explicitly incorporate an exponential factor and arrived at the expression:
\begin{align}
    \erfc(x) \simeq \exp\left(-x^2\right) \frac{1 + x (a_1 + x(a_2 + x(a_3 + a_4 x)))}{1 + x (b_1 + x(b_2 + x(b_3 + b_4 x)))}.
\end{align}
In this formula, I recast the Padé approximant using Horner's method, enabling a fast fused-multiply-add (FMA) evaluation, which offers performance benefits compared to sequentially executed multiplications and additions on modern computing architectures. The constants are given by:
\begin{equation}
\begin{array}{@{}l@{\qquad}l@{}}
    a_1 = 0.62752757356614562    & b_1 = 1.7559067406616582, \\
    a_2 = 0.23930090754727064    & b_2 = 1.2206294930724687, \\
    a_3 = 0.027343383166706994   & b_3 = 0.40102231129405383, \\
    a_4 = 0.00028157179125451775 & b_4 = 0.053043024006953015.
\end{array}
\end{equation}

\end{appendix}
\end{document}